\documentclass[aps,pra,twocolumn,superscriptaddress,floatfix,notitlepage]{revtex4-2}

\usepackage{amsmath, amssymb, mathtools}

\usepackage{graphicx}
\graphicspath{{./figures/}}
\usepackage[dvipsnames]{xcolor}

\usepackage{tikz}
\usetikzlibrary{arrows.meta, decorations.pathmorphing, calc}
\definecolor{hotcol}{RGB}{210,35,35}
\definecolor{medcol}{RGB}{35,150,35}
\definecolor{coldcol}{RGB}{35,75,210}
\definecolor{sprcol}{RGB}{220,110,10}
\definecolor{qbcol}{RGB}{15,25,55}
\definecolor{acol}{HTML}{6C3483}

\usepackage{booktabs}

\usepackage[colorlinks=true,citecolor=NavyBlue,linkcolor=RubineRed,urlcolor=NavyBlue]{hyperref}

\newcommand{\var}[1]{\operatorname{Var}(#1)}
\newcommand{\braket}[1]{\langle #1\rangle}
\newcommand{\e}[0]{\varepsilon}
\DeclarePairedDelimiter\bra{\langle}{\rvert}
\DeclarePairedDelimiter\ket{\lvert}{\rangle}

\newcommand{\tr}[0]{\operatorname{Tr}}
\newcommand{\Sig}{\braket{\Sigma}}
\newcommand{\half}{\tfrac{1}{2}}

\begin{document}

\title{
Thermodynamic uncertainty relations for a chiral three-terminal quantum machine
}

\author{Gaetano Sammartino}
\email{gaetano.sammartino@sns.it}
\affiliation{Scuola Normale Superiore, Piazza dei Cavalieri 7, I-56126 Pisa, Italy}

\author{Antonio D'Abbruzzo}
\affiliation{Scuola Normale Superiore, Piazza dei Cavalieri 7, I-56126 Pisa, Italy}
\affiliation{The Abdus Salam International Centre for Theoretical Physics, Strada Costiera 11, I-34151 Trieste, Italy}

\author{Vittorio Giovannetti}
\affiliation{NEST-CNR Scuola Normale Superiore, Piazza dei Cavalieri 7, I-56126 Pisa, Italy}

\author{Vasco Cavina}
\affiliation{Scuola Normale Superiore, Piazza dei Cavalieri 7, I-56126 Pisa, Italy}

\date{\today}

\begin{abstract}
    We derive thermodynamic uncertainty relations for a chiral quantum machine with three terminals, the minimal number for which work extraction can coexist with refrigeration or heat pumping, using harmonic oscillators or two-level systems as the working medium.
    We find that the mean entropy production is not sufficient to tightly bound the relative fluctuations of the stochastic work.
    Resolving the work into the three pairwise transport channels of the cycle, we bound its relative fluctuations through two additional quantities.
    The first measures the irreversibility of the process, and we relate it to the pseudo-entropy production that controls uncertainty relations for Markov jump processes. The second quantifies how much the channel contributions to the work oppose one another, and it tightens the bound in every hybrid regime that produces work. Finally,
    new uncertainty relations that depend only on the mean entropy production can be obtained from our bounds. For an oscillator-based machine these relations are tighter than other inequalities found in the literature in the same setting.
\end{abstract}

\maketitle

\section{\label{sec:intro}Introduction}

In nanoscale thermal machines the currents are inherently stochastic~\cite{pietzonka18, holubec21, cangemi24}, with fluctuations that can be comparable to or larger than their mean values. Thermodynamic uncertainty relations (TURs) lower-bound the relative fluctuations of a current $\phi$ in terms of the mean entropy production~\cite{horowitz20}.
Indicating with the subscript $F$ ({\it forward}) the standard realization of a protocol, a TUR valid for a discrete-time process under time-symmetric driving reads~\cite{proesmans17, hasegawa19a}
\begin{equation}
    \frac{\var{\phi}_F}{\braket{\phi}_F^2} \;\geq\; \frac{2}{e^{\Sig_F}-1},
    \label{eq:standard_tur}
\end{equation}
which, as $\Sig_F\to0$, reduces to the continuous-time form $\var{\phi}_F/\braket{\phi}_F^2 \geq 2/\Sig_F$ conjectured in Refs.~\cite{barato15, pietzonka16} and proved for the steady-state currents of Markov jump processes in Refs.~\cite{gingrich16, horowitz17}. In the quantum regime the continuous-time bound can be violated by coherent transport~\cite{agarwalla18, ptaszynski18, liu19, saryal19, rignonbret21, brandner25, mayo26}, and relations valid for quantum systems have been derived from estimation-theoretic arguments~\cite{guarnieri19, hasegawa20, vanvu22}.
The tightest constraint on the relative fluctuations of a current obeying an exchange fluctuation theorem in a process with fixed mean entropy production $\langle \Sigma \rangle_F$ has also been found in Ref.~\cite{timpanaro19} and reads
\begin{equation}
    \frac{\var{\phi}_F}{\braket{\phi}_F^2} \;\geq\; f(\Sig_F), \qquad f(x)=\mathrm{csch}^2\!\left[g(x/2)\right],
    \label{eq:timpanaro}
\end{equation}
where $g$ is the inverse of $y\mapsto y\tanh y$ on $y\geq0$.
Finally, it is possible to obtain tighter TURs by imposing more refined constraints that use the whole distribution of the entropy production, and not only its mean~\cite{ray23}.

The relations above assume that the {\it backward} process, in which the driving protocol is run in reverse, generates the same current statistics as the forward one.
In the context of this work, we refer to this condition as {\it forward-backward symmetry}.
Violations of the continuous-time bound can be observed if we depart from this assumption, as is the case for an underdamped charged particle in a magnetic field~\cite{chun19} and for chiral multi-terminal conductors~\cite{brandner18, macieszczak18}.
However, it has been shown~\cite{proesmans19, potts19} that a bound of the same form as Eq.~\eqref{eq:standard_tur} survives.
For a current $\phi$ the two directions enter together as
\begin{equation}
    \frac{\var{\phi}_F+\var{\phi}_B}{\left(\braket{\phi}_F+\braket{\phi}_B\right)^2} \;\geq\; \frac{1}{\exp\!\left[(\Sig_F+\Sig_B)/2\right]-1},
    \label{eq:symmetrized_tur}
\end{equation}
where the subscript $B$ denotes the statistics of the quantities of interest obtained in the backward version of the process.
In linear response, if a machine performs the same task in both directions, the ratio on the left-hand side is at least as large for the output current as for the input current~\cite{saryal22}.
Reference~\cite{francica22} also obtained the corresponding generalization of Eq.~\eqref{eq:timpanaro}, and Ref.~\cite{timpanaro26} that of the higher-moment bound of Ref.~\cite{ray23}.

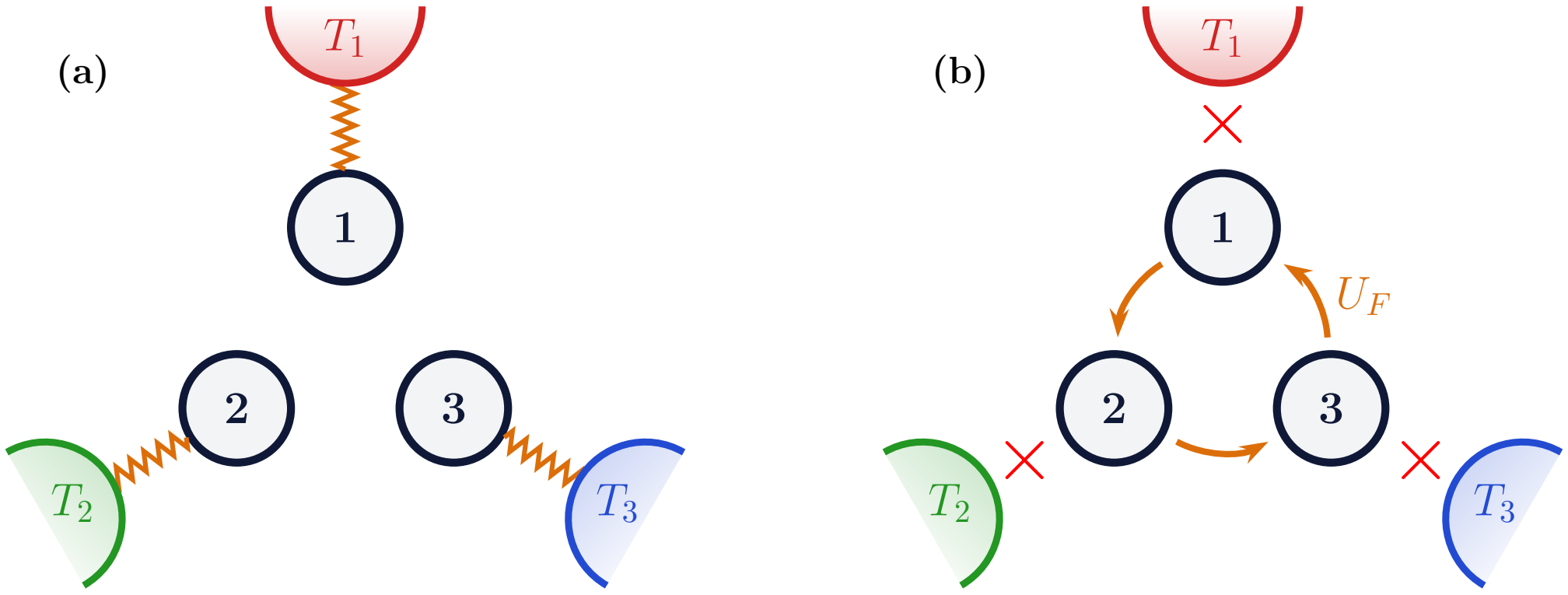
\begin{figure*}[t]
\centering
\resizebox{.75\textwidth}{!}{
\begin{tikzpicture}[
  qubit/.style={circle, draw=qbcol, fill=qbcol!5, line width=2.5pt, minimum size=1.2cm, font=\Large\bfseries, text=qbcol},
  spr/.style={decorate, decoration={zigzag, amplitude=3pt, segment length=5pt}, draw=sprcol, line width=1.5pt},
  cyc/.style={-{Stealth[length=9pt, width=6pt]}, draw=sprcol, line width=2pt},
  cross/.style={color=red, font=\Huge, text=red}
]
\node[font=\large\bfseries] at (-5.9, 2.2) {(a)};
\node[qubit] (q1a) at (-3.0, 0.5) {1};
\draw[spr] (q1a.90) -- ++(90:1.0) coordinate (s1);
\path[shade, bottom color=hotcol!30, middle color=white, top color=white, shading angle=0]
    ($(s1) + (90:0.80) + (180:0.85)$) arc[start angle=180, end angle=360, radius=0.85cm] -- cycle;
\draw[hotcol, line width=2.2pt] ($(s1) + (90:0.80) + (180:0.85)$) arc[start angle=180, end angle=360, radius=0.85cm];
\node[hotcol, font=\Large\bfseries] at ($(s1) + (90:0.45)$) {$T_1$};
\node[qubit] (q2a) at (-4.2,-1.5) {2};
\draw[spr] (q2a.210) -- ++(210:1.0) coordinate (s2);
\path[shade, bottom color=medcol!25, middle color=white, top color=white, shading angle=135]
    ($(s2) + (210:0.80) + (300:0.85)$) arc[start angle=-60, end angle=120, radius=0.85cm] -- cycle;
\draw[medcol, line width=2.2pt] ($(s2) + (210:0.80) + (300:0.85)$) arc[start angle=-60, end angle=120, radius=0.85cm];
\node[medcol, font=\Large\bfseries] at ($(s2) + (210:0.45)$) {$T_2$};
\node[qubit] (q3a) at (-1.8,-1.5) {3};
\draw[spr] (q3a.330) -- ++(330:1.0) coordinate (s3);
\path[shade, bottom color=coldcol!25, middle color=white, top color=white, shading angle=-135]
    ($(s3) + (330:0.80) + (60:0.85)$) arc[start angle=60, end angle=240, radius=0.85cm] -- cycle;
\draw[coldcol, line width=2.2pt] ($(s3) + (330:0.80) + (60:0.85)$) arc[start angle=60, end angle=240, radius=0.85cm];
\node[coldcol, font=\Large\bfseries] at ($(s3) + (330:0.45)$) {$T_3$};
\node[font=\large\bfseries] at (3.8, 2.2) {(b)};
\node[qubit] (q1b) at (6.7,  0.5) {1};
\node[qubit] (q2b) at (5.5, -1.5) {2};
\node[qubit] (q3b) at (7.9, -1.5) {3};
\draw[cyc, bend right=28, shorten <=4pt, shorten >=4pt] (q1b) to (q2b);
\draw[cyc, bend right=28, shorten <=4pt, shorten >=4pt] (q2b) to (q3b);
\draw[cyc, bend right=28, shorten <=4pt, shorten >=4pt] (q3b) to node[midway, right=3pt, text=sprcol, font=\Large\bfseries] {$U_F$} (q1b);
\coordinate (rb1) at ($(q1b.90) + (90:1.0)$);
\node[cross] at ($(q1b.90) + (90:0.5)$) {$\times$};
\path[shade, bottom color=hotcol!30, middle color=white, top color=white, shading angle=0]
    ($(rb1) + (90:0.80) + (180:0.85)$) arc[start angle=180, end angle=360, radius=0.85cm] -- cycle;
\draw[hotcol, line width=2.2pt] ($(rb1) + (90:0.80) + (180:0.85)$) arc[start angle=180, end angle=360, radius=0.85cm];
\node[hotcol, font=\Large\bfseries] at ($(rb1) + (90:0.45)$) {$T_1$};
\coordinate (rb2) at ($(q2b.210) + (210:1.0)$);
\node[cross] at ($(q2b.210) + (210:0.5)$) {$\times$};
\path[shade, bottom color=medcol!25, middle color=white, top color=white, shading angle=135]
    ($(rb2) + (210:0.80) + (300:0.85)$) arc[start angle=-60, end angle=120, radius=0.85cm] -- cycle;
\draw[medcol, line width=2.2pt] ($(rb2) + (210:0.80) + (300:0.85)$) arc[start angle=-60, end angle=120, radius=0.85cm];
\node[medcol, font=\Large\bfseries] at ($(rb2) + (210:0.45)$) {$T_2$};
\coordinate (rb3) at ($(q3b.330) + (330:1.0)$);
\node[cross] at ($(q3b.330) + (330:0.5)$) {$\times$};
\path[shade, bottom color=coldcol!25, middle color=white, top color=white, shading angle=-135]
    ($(rb3) + (330:0.80) + (60:0.85)$) arc[start angle=60, end angle=240, radius=0.85cm] -- cycle;
\draw[coldcol, line width=2.2pt] ($(rb3) + (330:0.80) + (60:0.85)$) arc[start angle=60, end angle=240, radius=0.85cm];
\node[coldcol, font=\Large\bfseries] at ($(rb3) + (330:0.45)$) {$T_3$};
\end{tikzpicture}
}
\caption{The machine cycle: (a)~thermalization stroke, in which each system equilibrates independently with its reservoir; (b)~driving stroke, in which the systems are disconnected from the reservoirs (crosses) and undergo the cyclic permutation $U_F$.}
\label{fig:cycle}
\end{figure*}
Such relations are very general, since their derivations are based on fluctuation-type theorems.
Because of such generality, specific models may exhibit fluctuations that are not necessarily captured by these TURs in a faithful manner.
It is therefore interesting to study nontrivial but exactly solvable models that may give additional insights~\cite{sacchi21, saryal21}.

In this work, we derive a family of TURs for a three-terminal machine in which the working medium consists of either three two-level systems or three harmonic oscillators driven by a chiral permutation. Our channel-resolved bounds improve the symmetrized version of Eq.~\eqref{eq:timpanaro} for the three-terminal setup and, for oscillators, they also provide a stronger version of Eq.~\eqref{eq:symmetrized_tur}.
Our bounds incorporate two additional quantities. The first measures the irreversibility of the process and is related to the pseudo-entropy production governing uncertainty relations for Markov jump processes~\cite{shiraishi21, vo22}. The second quantifies the extent to which work contributions from different channels oppose one another and tightens the bound in every work-producing hybrid regime.

Factoring out the dependence on these two quantities, we obtain new bounds that depend only on the mean entropy production. For oscillators the resulting relation generalizes to three terminals the inequality obtained for two oscillators in Ref.~\cite{sacchi21}. For two-level systems, we derive the exact lower envelope of the relative work fluctuations for every value of the mean entropy production in the two-terminal limit. At three terminals, we test this envelope numerically. In every configuration we sample, both the relative work fluctuations and our lower bounds lie above the two-terminal curve.

The paper is structured as follows.
First, in Sec.~\ref{sec:model} we describe our model for a chiral three-terminal machine, including a full characterization of its operating regimes and a description of the measurement protocol used to study its stochastic thermodynamics.
Sections~\ref{sec:bosonic} and~\ref{sec:fermionic} contain our results for the thermodynamic uncertainty relations, respectively for harmonic oscillators and for two-level systems.
We conclude by summarizing and discussing our findings in Sec.~\ref{sec:conclusion}.

\section{\label{sec:model}The model}

We consider two alternative scenarios in which three quantum systems, labeled $i=1,2,3$, are either two-level systems or harmonic oscillators,
with energy gaps $\e_1, \e_2, \e_3$, respectively.
The Hamiltonian can be compactly represented as $H = \sum_{i=1}^{3} \e_i b^{\dag}_i b_i$, where $b_i$ annihilates an excitation in system $i$: for the oscillators $[b_i, b^{\dag}_j] = \delta_{ij}$, while for the two-level systems $b_i = \ket{0}\!\bra{1}_i$ obeys $b_i^2 = 0$, so that each system holds at most one excitation.
We can define a thermal machine composed of two strokes~\cite{allahverdyan08, uzdin15, campisi15, molitor20}, as illustrated in Fig.~\ref{fig:cycle}:
\begin{enumerate}
    \item \emph{Thermalization.} Each system $i$ instantly thermalizes after being placed in contact with a reservoir at inverse temperature $\beta_i = 1/(k_{\mathrm B}T_i)$, with  
    $\beta_3 > \beta_2 > \beta_1$, so that reservoir $1$ is the hottest and reservoir $3$ the coldest. The state at the end of the stroke is the product of local Gibbs states, i.e., $\rho_{\text{th}} = \tau_1 \otimes \tau_2 \otimes \tau_3$, with $\tau_i = e^{-\beta_i H_i}/\tr(e^{-\beta_i H_i})$ and $H_i = \e_i b_i^\dagger b_i$.
    \item \emph{Driving.} The three systems undergo a global unitary $U_F$, modeled as an instantaneous gate with negligible switching cost. We take the driving unitary to be the following cyclic permutation of the system labels, $U_F\ket{n_1 n_2 n_3} = \ket{n_3 n_1 n_2}$. The subscript $F$ has been added to distinguish the unitary implemented in the actual \textit{forward process} from that of the backward process, in which the driving is governed by $U_B \coloneqq U_F^\dagger$. This distinction will be relevant to our treatment of TURs. The same working media, each system coupled to its own reservoir, also run autonomous three-terminal devices such as absorption refrigerators~\cite{linden10, mitchison19} and the quantum thermal transistor~\cite{joulain16}, where the systems interact through a time-independent coupling instead of being driven.
\end{enumerate}

The second stroke conserves the total excitation number but imposes a definite circulation: in the single-excitation subspace the dynamics is the directed cycle $\ket{100}\to\ket{010}\to\ket{001}\to\ket{100}$, which the backward protocol $U_B$ runs in reverse. We refer to this circulation as the chirality of the drive. 
The drive can nevertheless change the total energy because the three gaps generally differ.
Since during the second stroke the system is decoupled from the reservoirs, its energy variation will constitute the average work performed on the system during a cycle
\begin{equation} \label{eq:defwork}
   \braket{W}_F = \tr\big[(\rho'-\rho_{\text{th}}) H\big],
\end{equation}
where $\rho'$ is the final state after the stroke.
Similarly, the heat absorbed from the reservoir at inverse temperature $\beta_i$ during the thermalization is
\begin{equation} \label{eq:defheat}
    \braket{Q_i}_F = \tr\big[(\rho_{\text{th}}- \rho') H_i \big].
\end{equation}
Equations~\eqref{eq:defwork} and~\eqref{eq:defheat} allow us to fully characterize the functioning of our thermal machine at the average level, and determine its operating regimes.

\subsection{Operating regimes in a three-terminal machine}
Because the protocol is cyclic, the working systems return to their initial average energy at the end of each period, and the first and second laws read
\begin{equation}
    \braket{W}_F + \sum_{i} \braket{Q_i}_F = 0, \qquad \sum_{i} \beta_i \braket{Q_i}_F \leq 0.
\end{equation}
Evaluating all sign combinations consistent with both constraints yields the regimes in Tables~\ref{tab:regimes2res} and~\ref{tab:regimes3res}, an enumeration carried out for hybrid machines in Refs.~\cite{manzano20, cavaliere23}; in the thermoelectric context, Refs.~\cite{mazza14, benenti17} classify the work-producing regimes in which heat flows into the coldest reservoir, according to which reservoirs supply it. A hybrid machine is one able to perform two useful tasks in the same cycle~\cite{manzano20, cavaliere23, hammam24, lu23, cangemi24}. Table~\ref{tab:regimes2res} lists the two-reservoir regimes~\cite{buffoni19}, recovered as boundary cases when one heat flux vanishes. Table~\ref{tab:regimes3res} covers the genuinely three-reservoir regimes with all heat fluxes nonzero, including absorption refrigerators ($\braket{W}_F=0$, $\braket{Q_3}_F>0$), named after autonomous machines that cool with no work input at all~\cite{palao01, linden10, mitchison19}, and hybrid regimes such as those where work extraction ($\braket{W}_F<0$) and refrigeration ($\braket{Q_3}_F>0$) coexist. A three-reservoir machine is the minimal configuration in which work extraction can coexist with refrigeration or heat pumping, as Table~\ref{tab:regimes2res} shows.
\begin{table}[ht]
    \centering
    \begin{tabular}{ccc l}
        \toprule
    $\braket{Q_1}_F$ & $\braket{Q_3}_F$ & $\braket{W}_F$ & Regime \\
        \midrule
        $+$ & $-$ & $-$ & Heat engine \\
        $-$ & $+$ & $+$ & Refrigerator \\
        $+$ & $-$ & $+$ & Accelerator \\
        $-$ & $-$ & $+$ & Heater \\
        $0$ & $-$ & $+$ & Work-to-cold \\
        $-$ & $0$ & $+$ & Work-to-hot \\
        $+$ & $-$ & $0$ & Hot-to-cold \\
        \bottomrule
    \end{tabular}
    \caption{Two-reservoir regimes, recovered when one heat flux vanishes; the last three rows are their boundary cases. The intermediate reservoir plays no role and is omitted.}
    \label{tab:regimes2res}
\end{table}
\begin{table}[ht]
    \centering
    \begin{tabular}{cccc l}
        \toprule
        $\braket{Q_1}_F$ & $\braket{Q_2}_F$ & $\braket{Q_3}_F$ & $\braket{W}_F$ & Regime \\
        \midrule
        $+$ & $-$ & $-$ & $-$ & Heat engine \\
        $+$ & $+$ & $-$ & $-$ & Engine ($M$-assisted) \\
        $+$ & $-$ & $+$ & $-$ & Engine--refrigerator \\
        $-$ & $+$ & $-$ & $-$ & Engine--pump \\
        \midrule
        $+$ & $-$ & $-$ & $+$ & Accelerator \\
        $+$ & $+$ & $-$ & $+$ & Accelerator ($M$-assisted) \\
        $+$ & $-$ & $+$ & $+$ & Refrigerator \\
        $-$ & $\pm$ & $+$ & $+$ & Refrigerator--pump \\
        $-$ & $+$ & $-$ & $+$ & Pump \\
        $-$ & $-$ & $-$ & $+$ & Heater \\
        \midrule
        $+$ & $+$ & $-$ & $0$ & Hot-middle-to-cold \\
        $+$ & $-$ & $-$ & $0$ & Hot-to-middle-cold \\
        $-$ & $+$ & $-$ & $0$ & Absorption pump \\
        $+$ & $-$ & $+$ & $0$ & Absorption refrigerator \\
        \bottomrule
    \end{tabular}
    \caption{Regimes with three reservoirs and all heat fluxes nonzero. In the $M$-assisted regimes the intermediate reservoir (2) also supplies heat, and $\pm$ means either sign. Names follow Refs.~\cite{manzano20, cavaliere23}, in which a refrigerator does not heat the hottest reservoir; in this sense the refrigerator of Table~\ref{tab:regimes2res} is a refrigerator--pump. Upper block: work-producing ($\braket{W}_F<0$); middle block: work-consuming ($\braket{W}_F>0$); lower block: autonomous ($\braket{W}_F=0$).}
    \label{tab:regimes3res}
\end{table}

The two tables differ in the range of tasks the machine can perform simultaneously. With two reservoirs, each cycle is restricted to a single function: extracting work, transferring heat, or consuming work to drive heat against its natural direction. Introducing a third terminal removes this restriction, because the intermediate reservoir can serve as an additional heat source or sink. This extra degree of freedom also enables autonomous regimes in which heat circulates and cooling can be achieved without any work input~\cite{diaz21}.

Among the hybrid regimes of Table~\ref{tab:regimes3res}, exactly two produce work. The engine--refrigerator extracts work while cooling the coldest reservoir, whereas the engine--pump extracts work while pumping heat into the hottest one.

The regime in which the machine operates depends on the choice of gaps and temperatures, as in two-terminal machines whose drive conserves the number of excitations~\cite{campisi15, centamori25}. The two hybrid work-producing regimes require the gaps to be ordered as the temperatures $\e_3<\e_2<\e_1$. In the forward stroke each system receives the excitation of a neighbor, so every heat measures the occupation difference of a single pair, and the heat signs of these two regimes, together with the requirement of extracting work, fix the gaps in this order.

\subsection{\label{sec:tpm}Stochastic thermodynamics}

To define the stochastic work and heat as fluctuating quantities and go beyond the average description of Eqs.~\eqref{eq:defwork} and~\eqref{eq:defheat} we adopt the two-point measurement (TPM) protocol~\cite{esposito09, campisi11, talkner07a}, in which the energy is recorded by a projective measurement before and after the driving stroke. At the start of the stroke, a joint measurement of the local Hamiltonians $H_i$ projects the system onto a joint occupation eigenstate $\ket{\mathbf{n}} = \ket{n_1 n_2 n_3}$, where $n_i$ is the number of excitations in system $i$, with probability $p(\mathbf{n}) = \braket{\mathbf{n}|\rho_{\text{th}}|\mathbf{n}}$. After evolution under $U_F$, a second measurement in the same basis yields $\ket{\mathbf{m}} =  \ket{m_1 m_2 m_3}$. The stochastic work $W = \sum_i \e_i(m_i - n_i)$ then has the distribution
\begin{equation}
    P_F(W) = \sum_{\mathbf{n}, \mathbf{m}} p(\mathbf{n})\, P_F(\mathbf{m}|\mathbf{n})\, \delta\!\left(W - \textstyle\sum_i \e_i(m_i - n_i)\right), \label{eq:workdef}
\end{equation}
where $P_F(\mathbf{m}|\mathbf{n}) = |\braket{\mathbf{m}|U_F|\mathbf{n}}|^2$ are the transition probabilities in the forward process.
Since thermalization restores the local Gibbs state of system $i$, the mean heat it absorbs from reservoir $i$ equals the negative of its mean energy change during the drive. Taking $Q_i$ to be minus the energy change of system $i$ under $U_F$, we obtain
\begin{equation} \label{eq:heatdef}
    P_F(Q_i) = \sum_{\mathbf{n}, \mathbf{m}} p(\mathbf{n})\, P_F(\mathbf{m}|\mathbf{n})\, \delta\!\left(Q_i - \e_i(n_i - m_i)\right),
\end{equation}
so that $W + \sum_i Q_i = 0$ holds realization by realization, and $\Sigma_{\mathbf{n}\to\mathbf{m}} = -\sum_i \beta_i Q_i$.

Assuming microreversibility, the time-reversed counterpart of the process $U_F$ is simply $U_B = U_F^{\dag}$~\cite{esposito09, campisi11, andrieux09}. The backward process then starts from $\ket{\mathbf{m}}$ with probability $p(\mathbf{m})$ and reaches $\ket{\mathbf{n}}$ with probability $P_B(\mathbf{n}|\mathbf{m}) \coloneqq |\braket{\mathbf{n}|U_B|\mathbf{m}}|^2$.
With the joint probabilities $P_F(\mathbf{n},\mathbf{m})\coloneqq p(\mathbf{n})P_F(\mathbf{m}|\mathbf{n})$ and $P_B(\mathbf{m},\mathbf{n})\coloneqq p(\mathbf{m})P_B(\mathbf{n}|\mathbf{m})$, it is immediate to derive the detailed fluctuation theorem~\cite{campisi15}
\begin{equation}
    \label{eq:fluctuation_theorem}
    \frac{P_F(\mathbf{n}, \mathbf{m})}{P_B(\mathbf{m}, \mathbf{n})} = \frac{p(\mathbf{n})}{p(\mathbf{m})} = e^{\Sigma_{\mathbf{n}\to\mathbf{m}}},
\end{equation}
where $\Sigma_{\mathbf{n}\to\mathbf{m}} = \sum_i \beta_i \e_i (m_i - n_i)$ is the stochastic entropy production of the transition $\mathbf{n}\to\mathbf{m}$. 
The moments of every stochastic quantity $\phi = W, Q_i, \Sigma$ follow directly from $P_F$ and $P_B$. We write $\braket{\phi}_X$, $\braket{\phi^2}_X$, and $\var{\phi}_X \coloneqq \braket{\phi^2}_X-\braket{\phi}_X^2$ for the mean, second moment, and variance of $\phi$ under $P_X$, with $X=F,B$, while we drop the index when considering the symmetrized average, i.e., $\braket{\phi} \coloneqq \half(\braket{\phi}_F+\braket{\phi}_B)$. These unsubscripted averages are the moments of a single distribution, the symmetrized mixture,
\begin{equation}
    p(\phi) \coloneqq \half\left[P_F(\phi)+P_B(\phi)\right],
    \label{eq:mixture_main}
\end{equation}
which describes the protocol that runs the forward or the backward stroke with equal probability.
Equation~\eqref{eq:fluctuation_theorem} is the starting point of Eq.~\eqref{eq:symmetrized_tur}, which therefore holds for the thermodynamic cycle presented above. Equations~\eqref{eq:standard_tur} and~\eqref{eq:timpanaro}, instead, are written for the forward process on its own, which the chiral drive makes forward-backward asymmetric, so neither of them is guaranteed~\cite{potts19, chun19}.
Both are restored by the symmetrized averages, which obey a fluctuation theorem of their own (Appendix~\ref{app:fluctuation_theorem}).

\section{\label{sec:bosonic}TUR\lowercase{s} for harmonic oscillators}

We now derive an explicit uncertainty relation for the work in the model of Sec.~\ref{sec:model}. Since the work essentially comes from moving excitations among the sites, the core idea is to decompose the work moments into three contributions coming from pairwise transport channels; the full derivation is provided in Appendix~\ref{app:work_tur}. Here $n_i=(e^{x_i}-1)^{-1}$ denotes the mean thermal occupation of oscillator $i$, with $x_i\coloneqq\beta_i\e_i>0$ its dimensionless gap. The symmetrized averages of work and entropy production split as $\braket{W} = \sum_{(ij)}\braket{W_{ij}}$ and $\Sig = \sum_{(ij)}\braket{\Sigma_{ij}}$, with
\begin{equation} \label{eq:firstmom}
    \braket{W_{ij}} = \half(n_j - n_i)(\e_i - \e_j),\quad
    \braket{\Sigma_{ij}} = \half(n_j - n_i)\,x_{ij},
\end{equation}
where the sum runs over the pairs $(ij)\in\{12,23,31\}$ and $x_{ij}\coloneqq\beta_i\e_i - \beta_j\e_j$ denotes the affinity of the pair, while the second moment results in
\begin{equation}
    \braket{W^2}=\sum_{(ij)}\half\!\left[(n_j-n_i)^2+V_i+V_j\right](\e_i-\e_j)^2,
    \label{eq:pairwise_general}
\end{equation}
with $V_i=n_i(1+n_i)$ the variance of a single occupation. Notice that, while the splitting in Eq.~\eqref{eq:firstmom} follows from the definition of first moments, the splitting of $\braket{W^2}$ in Eq.~\eqref{eq:pairwise_general} is a peculiarity of the three-terminal model considered here and follows from a cancellation of the cross correlation terms.

\begin{figure*}[t]
    \centering
    \includegraphics[width=\textwidth]{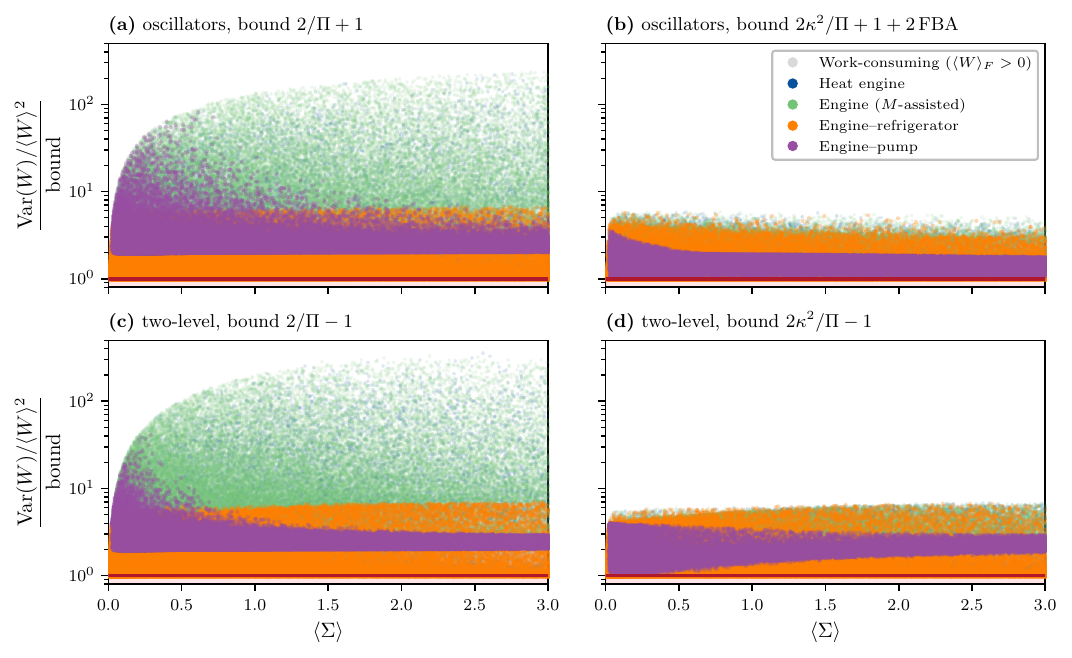}
    \caption{\label{fig:saturation}
    Relative fluctuations divided by the channel-resolved bounds, versus $\Sig$: harmonic oscillators with (a)~$2/\Pi+1$ and (b)~Eq.~\eqref{eq:kappa_bound_bose}; two-level systems with (c)~$2/\Pi-1$ and (d)~Eq.~\eqref{eq:kappa_bound}. The bound is the floor at unity, and no configuration falls below it. Colors give the forward operating regime of Table~\ref{tab:regimes3res}; gray points consume work in the forward process and spread over the whole sampled region, drawn underneath the colored ones. Heat-engine points occupy the same region as the $M$-assisted ones and are drawn beneath them. For each medium about $3.2\times10^5$ configurations are importance-sampled over $(\e_i,\beta_i)$, from broad, near-equilibrium, regime-targeted and nearly two-terminal distributions, keeping $|\braket{W}|>0.05\,\var{W}^{1/2}$, $0<\Sig\leq3$ and $0.2\leq\var{W}/\braket{W}^2\leq500$; the upper edges of the clouds reflect the sampled ranges and these filters.}
\end{figure*}

Using $1+n_i=n_ie^{x_i}$, the bracket in Eq.~\eqref{eq:pairwise_general} separates into $(n_j-n_i)\coth(x_{ij}/2)$ and $2(n_j-n_i)^2$, so that, with the channel coefficient $g_{ij}\coloneqq x_{ij}\coth(x_{ij}/2)$,
\begin{equation}
    \braket{W^2} = \sum_{(ij)}\frac{g_{ij}}{\braket{\Sigma_{ij}}}\braket{W_{ij}}^2
    \;+\; 4\sum_{(ij)}\braket{W_{ij}}^2.
    \label{eq:W2decomp_bose}
\end{equation}
The two terms are bounded separately. For the first we define two vectors, indexed by the pairs $k=(ij)$, with components $A_k=|\braket{W_{ij}}|$ and $B_k=\braket{\Sigma_{ij}}/g_{ij}=\half(n_j-n_i)\tanh(x_{ij}/2)$. For $x_i\ne x_j$, $B_k>0$ because the occupation decreases with $x$. Appendix~\ref{app:work_tur} treats pairs with $x_i=x_j$. From the Cauchy--Schwarz inequality we have
\begin{equation}
    \sum_k \frac{A_k^{2}}{B_k}\;\geq\;\frac{\bigl(\sum_k A_k\bigr)^{2}}{\sum_k B_k}
    \qquad(B_k>0),
    \label{eq:cs}
\end{equation}
where the left-hand side is the first term of Eq.~\eqref{eq:W2decomp_bose}, the numerator on the right is $\kappa^2\braket{W}^2$ and the denominator is $\Pi/2$, with
\begin{equation}
    \kappa\coloneqq\frac{\sum_{(ij)}|\braket{W_{ij}}|}{|\braket{W}|}\geq1,\qquad
    \Pi\coloneqq\sum_{(ij)}(n_j-n_i)\tanh\frac{x_{ij}}{2}.
    \label{eq:kappaD}
\end{equation}
The relative-fluctuation bounds below are written for $\braket{W}\ne0$ and $\Pi>0$. The second term is instead fixed exactly by the mean works of the two processes, and brings in a measure of the forward-backward asymmetry of the cycle: $4\sum_{(ij)}\braket{W_{ij}}^2=2\braket{W}^2(1+\mathrm{FBA})$, where we defined $\mathrm{FBA}\coloneqq(\braket{W}_F-\braket{W}_B)^2/(4\braket{W}^2)$, which quantifies how differently the forward and backward processes extract work on average and vanishes when they agree. Collecting the two estimates, we obtain our first main result
\begin{equation}
    \frac{\var{W}}{\braket{W}^2}\;\geq\;\frac{2\kappa^2}{\Pi}+1+2\,\mathrm{FBA}.
    \label{eq:kappa_bound_bose}
\end{equation}

The denominator $\Pi$ is what the Cauchy--Schwarz step produced, not a rewriting of the mean entropy production. Write $\Gamma^+_{ij}\coloneqq n_j(1+n_i)$ and $\Gamma^-_{ij}\coloneqq n_i(1+n_j)$ for the two directions in which the pair $(ij)$ can move an excitation. Their difference is the occupation difference $n_j-n_i$, while $n_i/(1+n_i)=e^{-x_i}$ makes their ratio $e^{x_{ij}}$, so that each term of $\Pi=2\sum_kB_k$ is the squared net transfer of its pair divided by the total, and
\begin{equation}
\begin{aligned}
    \Pi&=\sum_{(ij)}\frac{\left(\Gamma^+_{ij}-\Gamma^-_{ij}\right)^2}{\Gamma^+_{ij}+\Gamma^-_{ij}},\\
    \Sig&=\sum_{(ij)}\half\left(\Gamma^+_{ij}-\Gamma^-_{ij}\right)\ln\frac{\Gamma^+_{ij}}{\Gamma^-_{ij}}.
\end{aligned}
    \label{eq:pseudo_ep}
\end{equation}
For a Markov jump process whose transitions carry forward and backward probability fluxes $\half\Gamma^\pm_{ij}$, these are the pseudo-entropy production and the entropy production~\cite{shiraishi21, vo22}, and Eq.~\eqref{eq:cs} is the step that bounds the precision of a current by half the former. A stroke of our cycle can move several excitations across the same pair at once, so for oscillators the correspondence is one of form. Both weight the same net transfer of excitations, $\Pi$ by a factor that saturates as the affinity of the pair grows and $\Sig$ by the affinity itself, so $\Pi\leq\Sig$, the two meeting near equilibrium. Farther away a larger affinity no longer makes the transfers more directed, and the entropy production it costs buys no precision. That is the room Eq.~\eqref{eq:kappa_bound_bose} reads and $\Sig$ does not.

The channel opposition factor $\kappa$ is the work the three channels move divided by the work the machine delivers. Where $\Pi$ counts transfers and depends only on the dimensionless gaps, $\kappa$ weights each transfer by the work it carries, so the energies can be varied at fixed $\Sig$ and $\Pi$. It equals $1$ if and only if all nonzero mean channel works have the same sign. When channel contributions have opposite signs, $\kappa>1$ and the channel term $2/\Pi$ in Eq.~\eqref{eq:kappa_bound_bose} is multiplied by $\kappa^2$. Among the forward work-producing regimes of Table~\ref{tab:regimes3res}, only the heat engine permits alignment, for $\e_3\leq\e_2\leq\e_1$ with at least one strict inequality. The $M$-assisted engine and both work-producing hybrids have opposing channel contributions. Dropping both $\kappa$ and FBA and using $\Pi\leq\Sig$ gives the configuration-independent bound
\begin{equation}
    \frac{\var{W}}{\braket{W}^2} \;\geq\; \frac{2}{\Sig}+1,
    \label{eq:work_tur_bose}
\end{equation}
which lies above the benchmark $f(\Sig)$ of Eq.~\eqref{eq:timpanaro} at every entropy production, since $2/\Sig+1>2/\Sig>f(\Sig)$. At this level of description it cannot be improved: two-terminal configurations of the cycle approach it at every entropy production, so it is the floor of the relative fluctuations at fixed $\Sig$, and no other function of $\Sig$ can be a valid bound and lie above it. Equation~\eqref{eq:work_tur_bose} extends to the three-terminal cycle the inequality obtained for an Otto engine of two harmonic oscillators coupled by a beam-splitter interaction~\cite{sacchi21}, where the relative fluctuations obey $\var{W}/\braket{W}^2 = u\coth(u/2)/\Sig+1$ with $u$ the single affinity; our exact ratio reproduces that relation in the two-terminal limit. The extension is not automatic, because the two-mode result rests on the work being a deterministic multiple of one heat. That fails for our machine, and what replaces it is the decomposition into the three pairwise channels.

Equation~\eqref{eq:timpanaro} is not the sharpest relation one can find. Keeping the whole distribution of the entropy production, rather than its mean, Ref.~\cite{timpanaro26} obtains a family of bounds, labeled by a parameter $\alpha$, whose $\alpha=\tfrac12$ member reads
\begin{equation}
    \frac{\var{W}_F+\var{W}_B}{(\braket{W}_F+\braket{W}_B)^2}\;\geq\;\half\left[\frac{1}{\braket{\tanh(\Sigma/2)}}-1\right],
    \label{eq:t26_original}
\end{equation}
where the average of $\tanh(\Sigma/2)$ takes the same value on $P_F$, on $P_B$ and on their mixture, so that it does not matter which one is used. Its left-hand side is not the quantity we bound: it combines the two directional variances, whereas $\var{W}$ is the variance of the mixture, and the two differ precisely by the forward-backward asymmetry. Written on $\var{W}$, Eq.~\eqref{eq:t26_original} becomes
\begin{equation}
    \frac{\var{W}}{\braket{W}^2}\;\geq\;\frac{1}{\braket{\tanh(\Sigma/2)}}-1+\mathrm{FBA}.
    \label{eq:higher_moment}
\end{equation}
The asymmetry is a property of the machine, not of the way the bound is written, and here it enters with weight one, as it must for every process obeying a fluctuation theorem, whereas for oscillators Eq.~\eqref{eq:kappa_bound_bose} doubles it. The difference between the two bounds is
\begin{equation}
    \frac{2(\kappa^2-1)}{\Pi}+\mathrm{FBA}+\left(2+\frac{2}{\Pi}-\frac{1}{\braket{\tanh(\Sigma/2)}}\right),
\end{equation}
and the last bracket is positive for every configuration (Appendix~\ref{app:t26}), so Eq.~\eqref{eq:kappa_bound_bose} is tighter than Eq.~\eqref{eq:higher_moment} throughout.
Saturation of the directional bound~\eqref{eq:t26_original} requires the forward observable to have the form $a+b\tanh(\Sigma/2)$ for constants $a,b$~\cite[Eq.~(20)]{timpanaro26}. Such an observable is bounded, while the oscillator work has unbounded support whenever two gaps differ, since a stroke can transfer arbitrarily many excitations between them.
Figure~\ref{fig:saturation}(a,b) compares the relative fluctuations with the weaker form $2/\Pi+1$ and with Eq.~\eqref{eq:kappa_bound_bose} over sampled configurations of the machine.

\section{\label{sec:fermionic}TUR\lowercase{s} for two-level systems}

\begin{figure*}[t]
    \centering
    \includegraphics[width=\textwidth]{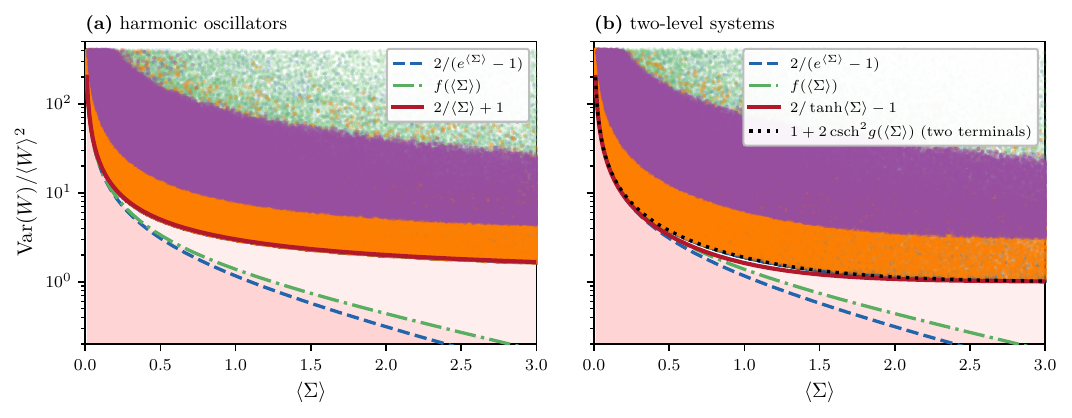}
    \caption{\label{fig:landscape}
    Relative fluctuations of the work versus $\Sig$ for (a)~harmonic oscillators and (b)~two-level systems. Dashed blue: $2/(e^{\Sig}-1)$, Eq.~\eqref{eq:universal_symmetrized_tur}, the discrete-time relation of Ref.~\cite{proesmans17} applied to the symmetrized statistics. Dot-dashed green: the benchmark $f(\Sig)$ of Eq.~\eqref{eq:timpanaro}, from Ref.~\cite{timpanaro19}. Solid red: the configuration-independent bounds derived here, Eq.~\eqref{eq:work_tur_bose} in~(a) and Eq.~\eqref{eq:work_tur_simplified} in~(b). Light-red fills mark the region each bound excludes. Dotted black in~(b): $1+2\,\mathrm{csch}^2 g(\Sig)$, obtained in Appendix~\ref{app:work_tur}. It is not a bound competing with the others but the floor of the data, the smallest relative fluctuations at two terminals at a given $\Sig$. Two-terminal configurations approach it, and none of the configurations sampled here falls below it. For oscillators that floor is $2/\Sig+1$, already drawn in~(a) as the solid curve. Colors and sampling as in Fig.~\ref{fig:saturation}.}
\end{figure*}

We now replace the oscillators with two-level systems, keeping the same cycle. The thermal occupation of system $i$ is then $f_i=(1+e^{x_i})^{-1}$, and Eqs.~\eqref{eq:firstmom} and~\eqref{eq:pairwise_general} hold with $n_i$ replaced by $f_i$ and $V_i=f_i(1-f_i)$. Since the occupation of a two-level system takes only the values $0$ and $1$, the bracket in Eq.~\eqref{eq:pairwise_general} reduces to $(f_j-f_i)\coth(x_{ij}/2)$: the squared occupations cancel against $(f_j-f_i)^2$ instead of adding to it, and only the first term of Eq.~\eqref{eq:W2decomp_bose} survives,
\begin{equation}
    \braket{W^2} = \sum_{(ij)}\frac{g_{ij}}{\braket{\Sigma_{ij}}}\braket{W_{ij}}^2 .
    \label{eq:W2decomp_main}
\end{equation}
The Cauchy--Schwarz step is unchanged, with $\kappa$ and $\Pi$ defined as in Eq.~\eqref{eq:kappaD} with $f_i$ in place of $n_i$, and with $\Gamma^+_{ij}=f_j(1-f_i)$ and $\Gamma^-_{ij}=f_i(1-f_j)$ in Eq.~\eqref{eq:pseudo_ep}, and we obtain
\begin{equation}
    \frac{\var{W}}{\braket{W}^2}\;\geq\;\frac{2\kappa^2}{\Pi}-1.
    \label{eq:kappa_bound}
\end{equation}
Because each two-level system holds at most one excitation, the additive constant becomes $-1$ and the FBA term disappears altogether. Since $\kappa\geq1$, Eq.~\eqref{eq:kappa_bound} implies
\begin{equation}
    \frac{\var{W}}{\braket{W}^2} \;\geq\; \frac{2}{\Pi}-1,
    \label{eq:work_tur}
\end{equation}
which grows as $2/\Sig$ near equilibrium, where $\Pi$ and $\Sig$ coincide at leading order. For two-level systems $\Pi$ is also bounded by $\tanh\Sig$, because the occupations lie in $(0,\tfrac12)$ and $\tanh$ is concave on the positive axis; this gives the configuration-independent bound
\begin{equation}
    \frac{\var{W}}{\braket{W}^2} \;\geq\; \frac{2}{\tanh\Sig}-1,
    \label{eq:work_tur_simplified}
\end{equation}
and the hierarchy
\begin{equation}
    \frac{2}{e^{\Sig}-1}\;\leq\;\frac{2}{\tanh\Sig }-1\;\leq\;\frac{2}{\Pi}-1\;\leq\;\frac{\var{W}}{\braket{W}^2},
    \label{eq:hierarchy_full}
\end{equation}
where the first inequality follows from $(t^2+3)-2(t+1)=(t-1)^2\geq0$ with $t=e^{\Sig}$. When two of the three systems are made identical, in gap and in temperature, the channel joining them carries nothing and the cycle reduces to an exchange between two terminals. There the Cauchy--Schwarz step is saturated and the relative fluctuations take the exact form $u\coth(u/2)/\Sig-1$, the two-qubit relation of Ref.~\cite{sacchi21}.

At two terminals the relative fluctuations cannot fall below $1+2\,\mathrm{csch}^2 g(\Sig)$, the dotted curve of Fig.~\ref{fig:landscape}(b), and no three-terminal configuration we sample falls below it either. That curve is the floor of the data rather than a bound competing with ours, and it caps any bound written as a function of $\Sig$, Eq.~\eqref{eq:work_tur_simplified} included. Equations~\eqref{eq:work_tur} and~\eqref{eq:kappa_bound} escape the cap, because they read the individual gaps and temperatures instead of the mean entropy production, and on every configuration we sample they lie above that curve.

\subsection{\label{sec:timpanaro}Channel resolution and the entropy-production statistics}

For two-level systems $\Pi$ can be read off the statistics of the entropy production. A stroke of the cycle either leaves the three occupations untouched or exchanges those of a single pair, so the stochastic entropy production takes only the values $0$ and $\pm x_{ij}$, and averaging $\tanh(\Sigma/2)$ over the mixture returns $\Pi/2$. The denominator of our bound is thus not an independent quantity but twice the average that Ref.~\cite{timpanaro26} uses, and Eq.~\eqref{eq:work_tur} is precisely that relation stripped of its FBA term. The term is missing because the asymmetry enters our bounds only through the sum-of-squares part of the second moment, which is absent when each system holds at most one excitation.
In the mixture the two directions of the exchange across the pair $(ij)$ occur with probabilities $\half\Gamma^+_{ij}$ and $\half\Gamma^-_{ij}$, so the correspondence of Eq.~\eqref{eq:pseudo_ep} is literal here and $\Pi$ is the pseudo-entropy production of these exchanges.

What the channel resolution adds on top is the opposition between the channels. Equations~\eqref{eq:kappa_bound} and~\eqref{eq:higher_moment} differ by
\begin{equation}
    \frac{2(\kappa^2-1)}{\Pi}-\mathrm{FBA},
\end{equation}
so ours is the sharper of the two whenever the cancellation among the channel contributions costs more precision than the asymmetry between the two directions of the drive. Neither effect is visible to $f(\Sig)$, which depends on the mean entropy production and nothing else, and our bound stays above it on every configuration, because $\Pi=2\braket{\tanh(\Sigma/2)}$ and $1/\braket{\tanh(\Sigma/2)}-1\geq f(\Sig)$ for any distribution obeying the exchange fluctuation theorem~\cite{ray23}.

Figure~\ref{fig:landscape} collects the relative fluctuations of both media against the configuration-independent bounds, and Fig.~\ref{fig:saturation}(c,d) tests Eqs.~\eqref{eq:work_tur} and~\eqref{eq:kappa_bound} configuration by configuration.

\section{\label{sec:conclusion}Conclusions}
We have derived thermodynamic uncertainty relations for a chiral three-terminal quantum machine, with harmonic oscillators or two-level systems as the working medium.
The relative fluctuations of the work are bounded by two quantities that give additional information with respect to the standard average entropy production: $\Pi$, which weights each net transfer of excitations by a factor that saturates as the affinity grows, and $\kappa$, which measures how much the contributions of the three channels to the work oppose one another.
The two respond to different parameters: $\Pi$ depends only on the dimensionless gaps, whereas $\kappa$ also depends on the energies.
Our bounds thus constitute a refined approach in which additional information about the process (gauged through $\kappa$ and $\Pi$) leads to a more precise TUR, tightening the bound on work fluctuations.
Bounding both quantities in terms of the mean entropy production gives configuration-independent relations. For oscillators, this provides a tight bound and improves on Ref.~\cite{timpanaro26}, while for two-level systems the two approaches give comparable results, with differences reflecting the distinct information they include.

An interesting open question is whether it is possible to obtain refined bounds on work fluctuations that explicitly factor in the operating regime. In fact, in our case, different values of the channel opposition factor $\kappa$ are not directly related to the operating regime and therefore do not allow one to distinguish between different modes of operation.
Instead, TURs that acquire different characteristic properties across different operating regimes have been observed, for instance, in two-terminal conductors with broken time-reversal symmetry~\cite{taddei23}, in which the prefactors in the linear-response TURs for charge and heat currents depend on the Onsager coefficients and on the operating point through the ratio of the applied biases. 
Another appealing direction of research consists in extending our results to the case of more than three reservoirs and cycles composed of more than two strokes. 
In more complex network geometries, new features could emerge from the cross terms in the work variance.

\begin{acknowledgments}
A.D. acknowledges support from the European Union (ERC RAVE, Grant ID: 101053159) during the final stages of the work.
The model, the channel decomposition and the bounds are the authors' own, and the text was written by them. We used Claude Opus 5 (Anthropic) to help check calculations, prepare plotting code, and obtain the polynomial certificate in Appendix~\ref{app:t26}. We verified the certificate by exact symbolic calculation using SymPy. All results were verified by the authors, who take full responsibility for the content.
\end{acknowledgments}

\bibliographystyle{apsrev4-2}
\bibliography{references}

\clearpage
\onecolumngrid
\appendix

\section{Fluctuation theorem and benchmark bounds}
\label{app:fluctuation_theorem}

We recast the symmetrized moments used in the main text as the moments of a single distribution obeying the exchange fluctuation theorem. This is what licenses Eqs.~\eqref{eq:standard_tur} and~\eqref{eq:timpanaro} as benchmarks for the symmetrized data~\cite{hasegawa19a, timpanaro19}.

Let $P_F(W,\Sigma)$ and $P_B(W,\Sigma)$ be the forward and backward joint distributions. The detailed fluctuation theorem, in current variables, reads $P_F(W,\Sigma)/P_B(-W,-\Sigma)=e^{\Sigma}$. We define the \emph{symmetrized mixture}
\begin{equation}
    p(W,\Sigma) \coloneqq \half\!\left[P_F(W,\Sigma) + P_B(W,\Sigma)\right],
    \label{eq:mixture}
\end{equation}
which is the distribution of the protocol in which the forward or the backward stroke is run with probability $\half$ each. Using the identities $P_F(-W,-\Sigma)=e^{-\Sigma}P_B(W,\Sigma)$ and $P_B(-W,-\Sigma)=e^{-\Sigma}P_F(W,\Sigma)$, which follow directly from the detailed fluctuation theorem, the mixture satisfies the exchange fluctuation theorem \emph{in itself}:
\begin{equation}
    p(-W,-\Sigma) = e^{-\Sigma}\,p(W,\Sigma),
    \label{eq:mixture_ft}
\end{equation}
a transfer pointed out in Ref.~\cite{francica22}.
The moments of $p$ are exactly the symmetrized moments defined in Sec.~\ref{sec:tpm}: $\braket{W}=\half(\braket{W}_F+\braket{W}_B)$, $\braket{W^2}=\half(\braket{W^2}_F+\braket{W^2}_B)$, and $\Sig=\half(\Sig_F+\Sig_B)$. Its variance is
\begin{equation}
    \var{W} = \half\left(\var{W}_F + \var{W}_B\right) + \tfrac14\left(\braket{W}_F - \braket{W}_B\right)^2,
    \label{eq:varp_identity}
\end{equation}
the second term being $\mathrm{FBA}\braket{W}^2$ in the notation of Sec.~\ref{sec:bosonic}: it is nonnegative and vanishes only when the forward and backward strokes produce the same mean work.

Because $p$ obeys Eq.~\eqref{eq:mixture_ft}, every bound that follows from a single exchange fluctuation theorem applies directly to it. In particular Eq.~\eqref{eq:standard_tur}, which Ref.~\cite{hasegawa19a} derives from the fluctuation theorem with no further assumption, holds for the symmetrized moments,
\begin{equation}
    \frac{\var{W}}{\braket{W}^2} \geq \frac{2}{e^{\Sig} - 1},
    \label{eq:universal_symmetrized_tur}
\end{equation}
and so does Eq.~\eqref{eq:timpanaro}, giving $\var{W}/\braket{W}^2\geq f(\Sig)$.

It is worth distinguishing Eq.~\eqref{eq:universal_symmetrized_tur} from Eq.~\eqref{eq:symmetrized_tur}, which, for $\phi=W$ and with $\Sig=\half(\Sig_F+\Sig_B)$, constrains the \emph{directional} combination
\begin{equation*}
    \frac{\var{W}_F+\var{W}_B}{(\braket{W}_F+\braket{W}_B)^2}\;\geq\;\frac{1}{e^{\Sig}-1}.
    \tag{\ref{eq:symmetrized_tur}}
\end{equation*}
The two inequalities constrain different variances: Eq.~\eqref{eq:symmetrized_tur} controls the average of the two directional variances, whereas the decomposition of the main text computes the full symmetrized variance $\var{W}$. By Eq.~\eqref{eq:varp_identity} the two differ by $\mathrm{FBA}\braket{W}^2\geq0$, so $\var{W}$ is the larger of them, and Eq.~\eqref{eq:universal_symmetrized_tur} follows both directly from Eq.~\eqref{eq:mixture_ft} and, a fortiori, from Eq.~\eqref{eq:symmetrized_tur}. Since our bounds are derived for $\var{W}$, Eq.~\eqref{eq:universal_symmetrized_tur} is the appropriate benchmark for comparison.

The same distinction applies to Ref.~\cite{timpanaro26}, whose $\alpha=\tfrac12$ member, Eq.~\eqref{eq:t26_original} of the main text, constrains the directional combination as well,
\begin{equation*}
    \frac{\var{W}_F+\var{W}_B}{(\braket{W}_F+\braket{W}_B)^2}\;\geq\;\half\left[\frac{1}{\braket{\tanh(\Sigma/2)}}-1\right],
    \tag{\ref{eq:t26_original}}
\end{equation*}
so that Eq.~\eqref{eq:varp_identity} turns it into Eq.~\eqref{eq:higher_moment}: the forward-backward asymmetry enters the comparison through the left-hand side. The average of $\tanh(\Sigma/2)$ is the same in the two directions. Indeed the fluctuation theorem gives $\braket{\tanh(\Sigma/2)}_B=-\braket{e^{-\Sigma}\tanh(\Sigma/2)}_F$, and with $\tanh(\Sigma/2)(1+e^{-\Sigma})=1-e^{-\Sigma}$ and $\braket{e^{-\Sigma}}_F=1$,
\begin{equation}
    \braket{\tanh(\Sigma/2)}_F-\braket{\tanh(\Sigma/2)}_B=\braket{\tanh(\Sigma/2)(1+e^{-\Sigma})}_F=1-\braket{e^{-\Sigma}}_F=0,
    \label{eq:tanh_same}
\end{equation}
and both therefore equal the mixture average.

Near equilibrium Eq.~\eqref{eq:universal_symmetrized_tur} expands as $2/(e^{\Sig}-1) = 2/\Sig - 1 + \Sig/6 + \mathcal{O}(\Sig^3)$, so the continuous-time $2/\Sig$ scaling is recovered at leading order, with the additive constant $-1$ as its first correction.

\section{Derivation of the work bounds}
\label{app:work_tur}

We use $\rho_i$ for the mean occupation of system $i$, equal to $n_i$ for oscillators and to $f_i$ for two-level systems, and write $\delta_{ij}\coloneqq\rho_j-\rho_i$, $\eta_{ij}\coloneqq\e_i-\e_j$, $x_{ij}\coloneqq\beta_i\e_i-\beta_j\e_j$, with $V_i$ the variance of the occupation of a single system. Unless stated otherwise we assume $x_{ij}\neq0$ for every pair; the degenerate case $x_i=x_j$ is treated separately below.

The derivation proceeds in four steps, only one of which depends on the working medium. The stochastic work is a linear form in the measured occupations, which are statistically independent; the mean and the second moment therefore split into contributions from the three pairs of the cycle, with no cross terms; the working medium enters that splitting only through the single-system variance $V_i$; and the Cauchy--Schwarz inequality~\eqref{eq:cs} converts the splitting into a bound. The two media differ only at the third step, and the whole distance between Eqs.~\eqref{eq:kappa_bound_bose} and~\eqref{eq:kappa_bound} originates there.

\subsection{First moments and channel decomposition}

For the cyclic permutation $U_F\ket{n_1n_2n_3}=\ket{n_3n_1n_2}$ the forward stroke gives system $i$ the occupation that system $i-1$ had, and the backward stroke that of system $i+1$ (indices modulo 3). The heat first moments are $\braket{Q_i}_F = \e_i(\rho_i-\rho_{i-1})$ and $\braket{Q_i}_B=\e_i(\rho_i-\rho_{i+1})$. With $W=-\sum_i Q_i$ and the symmetrized average $\braket{\cdot}=\half(\braket{\cdot}_F+\braket{\cdot}_B)$ of Sec.~\ref{sec:tpm}, the means split into pairwise contributions,
\begin{align}
    \braket{W} &= \sum_{(ij)}\braket{W_{ij}}, & \braket{W_{ij}}&=\half\delta_{ij}\eta_{ij},\\
    \Sig &= \sum_{(ij)}\braket{\Sigma_{ij}}, & \braket{\Sigma_{ij}}&=\half\delta_{ij}x_{ij},
\end{align}
the sum running over $(ij)\in\{12,23,31\}$. Since the occupation decreases monotonically with $x$, $\delta_{ij}$ and $x_{ij}$ share their sign, so $\braket{\Sigma_{ij}}\geq0$, and the cyclic structure gives the zero-sum relations $\sum_{(ij)}\delta_{ij}=\sum_{(ij)}\eta_{ij}=\sum_{(ij)}x_{ij}=0$. Note also $\sum_{(ij)}\delta_{ij}x_{ij}=2\Sig$.

\subsection{An identity for the second moment common to both media}

The stochastic work in the forward and backward strokes is the linear form
\begin{align}
    W_F &= a_1\eta_{21}+a_2\eta_{32}+a_3\eta_{13},\\
    W_B &= a_1\eta_{31}+a_2\eta_{12}+a_3\eta_{23},
    \label{eq:WB_corrected}
\end{align}
in the measured occupations $a_i$, which are independent with mean $\rho_i$ and variance $V_i$. The variance of each stroke is then the sum of the $V_i$ weighted by the squared coefficient of $a_i$ in that stroke, so
\begin{equation}
    \half\!\left[\var{W}_F+\var{W}_B\right]=\sum_{(ij)}\half\!\left(V_i+V_j\right)\eta_{ij}^2.
    \label{eq:varsum}
\end{equation}
For the squared means we use an identity that involves only first moments. Using $\eta_{31}=-(\eta_{12}+\eta_{23})$, the two mean works are $\braket{W}_F=\eta_{12}(\rho_3-\rho_1)+\eta_{23}(\rho_3-\rho_2)$ and $\braket{W}_B=\eta_{12}(\rho_2-\rho_1)+\eta_{23}(\rho_3-\rho_1)$. Squaring and adding, the cross term combines through $(\rho_3-\rho_1)[(\rho_3-\rho_2)+(\rho_2-\rho_1)]=(\rho_3-\rho_1)^2$, giving
\begin{equation}
    \braket{W}_F^2+\braket{W}_B^2 = \sum_{(ij)}\delta_{ij}^2\eta_{ij}^2.
    \label{eq:meansq}
\end{equation}
Combining $\braket{W^2}=\half(\braket{W^2}_F+\braket{W^2}_B)$ with $\braket{W^2}_X=\braket{W}_X^2+\var{W}_X$ and Eqs.~\eqref{eq:varsum} and~\eqref{eq:meansq},
\begin{equation*}
    \braket{W^2}=\sum_{(ij)}\half\!\left[\delta_{ij}^2+V_i+V_j\right]\eta_{ij}^2,
    \tag{\ref{eq:pairwise_general}}
\end{equation*}
which is Eq.~\eqref{eq:pairwise_general} of the main text: the two media enter only through $V_i$.

\subsection{Harmonic oscillators}

For harmonic oscillators $V_i=n_i(1+n_i)$, and the bracket in Eq.~\eqref{eq:pairwise_general} splits as
\begin{equation}
    \delta_{ij}^2+V_i+V_j=\left(n_i+n_j+2n_in_j\right)+2\delta_{ij}^2 .
\end{equation}
Using $1+n_i=n_ie^{x_i}$,
\begin{equation}
    \frac{n_i+n_j+2n_in_j}{n_j-n_i}=\frac{e^{x_i}+e^{x_j}}{e^{x_i}-e^{x_j}}=\coth\!\frac{x_{ij}}{2},
    \label{eq:coth_bose}
\end{equation}
so the first piece is $\half\delta_{ij}\coth(x_{ij}/2)\,\eta_{ij}^2=g_{ij}\braket{W_{ij}}^2/\braket{\Sigma_{ij}}$ and the second is $\delta_{ij}^2\eta_{ij}^2=4\braket{W_{ij}}^2$, which is Eq.~\eqref{eq:W2decomp_bose}. This rewriting divides by $n_j-n_i$, so it fails on a degenerate pair, where $x_i=x_j$. There $\delta_{ij}$ vanishes and $\coth(x_{ij}/2)$ diverges, so their product is undefined. The bracket itself stays regular and equals $V_i+V_j$, which is also the limit of the product as $x_j\to x_i$. On a degenerate pair we therefore read $\delta_{ij}\coth(x_{ij}/2)$ as that limit. The two sums are estimated separately.

\paragraph{The channel term.} We use Eq.~\eqref{eq:cs}, with the index $k$ running over the three pairs and
\begin{equation}
    A_k=|\braket{W_{ij}}|,\qquad
    B_k=\frac{\braket{\Sigma_{ij}}}{g_{ij}}=\half\delta_{ij}\tanh\frac{x_{ij}}{2},
    \label{eq:cs_choice}
\end{equation}
with $B_k>0$ for $x_i\ne x_j$ because $\delta_{ij}$ and $x_{ij}$ share their sign. By the definition of $g_{ij}$ the left-hand side is the first sum of Eq.~\eqref{eq:W2decomp_bose}, the numerator on the right is $\bigl(\sum_{(ij)}|\braket{W_{ij}}|\bigr)^2=\kappa^2\braket{W}^2$, with $\kappa$ and $\Pi$ as in Eq.~\eqref{eq:kappaD}, and the denominator is $\sum_kB_k=\Pi/2$, so that the first sum is at least $2\kappa^2\braket{W}^2/\Pi$. By the triangle inequality $\kappa\geq1$, with equality if and only if all nonzero $\braket{W_{ij}}$ have the same sign. Taking the signed contributions in place of their absolute values gives the same estimate with $\kappa=1$.

\paragraph{Degenerate pairs.} The hypothesis $B_k>0$ of Eq.~\eqref{eq:cs} is not automatic. It holds whenever $x_i\neq x_j$, and fails only on a pair with $x_i=x_j$. Such a pair is admissible, because two systems can have $x_i=x_j$ with different gaps. It is therefore not the two-terminal limit treated below, which also requires $\e_i=\e_j$. A degenerate pair is excluded from the sum at no cost, because it has $\delta_{ij}=0$ and hence $\braket{W_{ij}}=\braket{\Sigma_{ij}}=0$: the sums $\sum_kA_k$ and $\sum_kB_k$ are unchanged, while the term it removes from the left-hand side, $\half(V_i+V_j)\eta_{ij}^2$, is nonnegative, so the resulting inequality holds a fortiori. If two pairs are degenerate, all three $x_i$ coincide and $\braket{W}=\Sig=0$. This clause applies verbatim to the two-level case below.

\paragraph{The sum-of-squares term.} For the second sum we use the identity, valid for any three-vectors $\boldsymbol\delta,\boldsymbol\eta$ whose entries sum to zero,
\begin{equation}
    2\sum_{(ij)}\delta_{ij}^2\eta_{ij}^2-\Big(\sum_{(ij)}\delta_{ij}\eta_{ij}\Big)^2=(\delta_{12}\eta_{23}-\delta_{23}\eta_{12})^2\geq0,
    \label{eq:chiral}
\end{equation}
verified by direct expansion: setting $\mu_1=\delta_{12}\eta_{12}$, $\mu_2=\delta_{23}\eta_{23}$, $\nu_1=\delta_{12}\eta_{23}$ and $\nu_2=\delta_{23}\eta_{12}$, one has $\nu_1\nu_2=\mu_1\mu_2$, and the left-hand side reduces to $(\nu_1-\nu_2)^2$. By Eq.~\eqref{eq:meansq}, $4\sum_{(ij)}\braket{W_{ij}}^2=\braket{W}_F^2+\braket{W}_B^2$, while $\sum_{(ij)}\delta_{ij}\eta_{ij}=\braket{W}_F+\braket{W}_B$, so Eq.~\eqref{eq:chiral} is the elementary inequality $p^2+q^2\geq\half(p+q)^2$ applied to the two directional mean works, and $\delta_{12}\eta_{23}-\delta_{23}\eta_{12}=\braket{W}_B-\braket{W}_F$ identically. The second sum is therefore fixed exactly,
\begin{equation}
    4\sum_{(ij)}\braket{W_{ij}}^2 = 2\braket{W}^2+\half\bigl(\braket{W}_F-\braket{W}_B\bigr)^2
    = 2\braket{W}^2\left(1+\mathrm{FBA}\right).
    \label{eq:chiral_slack}
\end{equation}

\paragraph{The bound.} Adding the two estimates, $\braket{W^2}\geq2\kappa^2\braket{W}^2/\Pi+2\braket{W}^2(1+\mathrm{FBA})$, and subtracting $\braket{W}^2$ gives Eq.~\eqref{eq:kappa_bound_bose}. Written as a ratio this presupposes $\braket{W}\neq0$ and $\Pi>0$; the exception-free form is
\begin{equation}
    \Pi\var{W}\;\geq\;2\Bigl(\sum_{(ij)}|\braket{W_{ij}}|\Bigr)^2+\Pi\left[\braket{W}^2+\half\bigl(\braket{W}_F-\braket{W}_B\bigr)^2\right],
\end{equation}
which holds for every admissible configuration. Since $\lvert\tanh(x_{ij}/2)\rvert\leq\lvert x_{ij}\rvert/2$ and $\delta_{ij}x_{ij}\geq0$, each channel satisfies $\delta_{ij}\tanh(x_{ij}/2)\leq\delta_{ij}x_{ij}/2$. Summing gives $\Pi\leq\Sig$, which together with $\kappa\geq1$ and $\mathrm{FBA}\geq0$ yields Eq.~\eqref{eq:work_tur_bose}.

\paragraph{Two-terminal limit.} In the limit $\e_2=\e_3$, $x_2=x_3$, the pair $(23)$ carries $\delta_{23}=\eta_{23}=0$ and drops out, while $(12)$ and $(31)$ are mirror images: their contributions to the work have the same sign, so $\kappa=1$, and Eq.~\eqref{eq:chiral} is an equality. With the single affinity $u\coloneqq x_{12}=-x_{31}$, $\delta\coloneqq n_2-n_1$ and $\eta\coloneqq\eta_{12}$,
\begin{equation}
    \braket{W}=\delta\,\eta,\quad
    \braket{W^2}=\delta\coth\!\tfrac{u}{2}\,\eta^2+2\delta^2\eta^2,\quad
    \Sig=\delta\,u,
\end{equation}
so that
\begin{equation}
    \frac{\var{W}}{\braket{W}^2}=\frac{u\coth(u/2)}{\Sig}+1,
    \label{eq:sacchi_reduction}
\end{equation}
the relation obtained for an Otto engine of two harmonic oscillators in Ref.~\cite[Eq.~(25)]{sacchi21}, which saturates $2/\Sig+1$ only as $u\to0$. The three-terminal content is that the same additive constant is reproduced with no degeneracy at all: it belongs to the pairwise structure of the cycle, while by Eq.~\eqref{eq:chiral_slack} the drive adds the forward-backward asymmetry on top of it.

\subsection{Two-level systems}

For two-level systems $a_i\in\{0,1\}$, so $V_i=f_i(1-f_i)$ and the bracket in Eq.~\eqref{eq:pairwise_general} collapses,
\begin{equation}
    \delta_{ij}^2+V_i+V_j = (f_j-f_i)^2+f_i(1-f_i)+f_j(1-f_j)=f_i+f_j-2f_if_j,
\end{equation}
the squared-occupation terms cancelling instead of doubling. With $1-f_i=f_ie^{x_i}$ the computation of Eq.~\eqref{eq:coth_bose} gives $(f_i+f_j-2f_if_j)/(f_j-f_i)=\coth(x_{ij}/2)$ again, so the second moment reduces to the first sum of Eq.~\eqref{eq:W2decomp_bose} alone, which is Eq.~\eqref{eq:W2decomp_main}. The choice~\eqref{eq:cs_choice} in Eq.~\eqref{eq:cs} then gives $\braket{W^2}\geq2\kappa^2\braket{W}^2/\Pi$ and, subtracting $\braket{W}^2$, Eq.~\eqref{eq:kappa_bound}. The exception-free form is $\Pi\var{W}\geq2\bigl(\sum_{(ij)}|\braket{W_{ij}}|\bigr)^2-\Pi\braket{W}^2$, which holds for every admissible configuration, the fully degenerate one $x_1=x_2=x_3$ included, where it reads $0\geq0$. Keeping $g_{ij}$ exact is essential: relaxing it to its floor $g_{ij}\geq2$ collapses the denominator to $\Sig$ and recovers only the weaker $2/\Sig-1$.

\paragraph{Configuration-independent corollary.} To bound $\Pi$ globally we define the total absolute occupation difference $K=\sum_{(ij)}|\delta_{ij}|$. Ordering the occupations as $f_{(1)}\leq f_{(2)}\leq f_{(3)}$, the pairwise absolute differences telescope, giving $K=2(\max_i f_i-\min_i f_i)$. Since $x_i>0$ forces $f_i\in(0,\tfrac12)$, we have $0<K<1$, assuming the occupations are not all equal, in which case $\braket{W}=0$. Writing $\Pi=K\sum_{(ij)}\lambda_{ij}\tanh(|x_{ij}|/2)$ with weights $\lambda_{ij}=|\delta_{ij}|/K$, concavity of $\tanh$ and Jensen's inequality give
\begin{equation}
    \Pi\leq K\tanh\!\frac{\Sig}{K},
\end{equation}
the argument being $\Sig/K$ because $\sum_{(ij)}|\delta_{ij}||x_{ij}|=2\Sig$. The inequality
\begin{equation}
    k\tanh(y)\leq\tanh(ky)\qquad k\in[0,1],\ y\geq0,
    \label{eq:sublin}
\end{equation}
is again a consequence of the concavity of $\tanh$ together with $\tanh0=0$. Taking $k=K$ and $y=\Sig/K$ gives $K\tanh(\Sig/K)\leq\tanh\Sig$, hence $\Pi\leq\tanh\Sig$ and Eq.~\eqref{eq:work_tur_simplified}.

\paragraph{Near-equilibrium expansion.} Let all three $x_i$ approach a common value $x^*$, and write $f^*=(1+e^{x^*})^{-1}$ and $V^*=f^*(1-f^*)$. Since $\mathrm{d}f_i/\mathrm{d}x_i=-f_i(1-f_i)$, the occupation differences linearize as $\delta_{ij}\simeq V^*x_{ij}$, so that
\begin{equation}
    \Sig\simeq\frac{V^*}{2}\sum_{(ij)}x_{ij}^2,\qquad
    \Pi\simeq\Sig-\frac{V^*}{24}\sum_{(ij)}x_{ij}^4,
\end{equation}
using $\tanh z=z-z^3/3+\mathcal{O}(z^5)$. Expanding $2/\Pi-1$ to first order in the correction,
\begin{equation}
    \frac{2}{\Pi}-1\simeq\frac{2}{\Sig}+\frac{\sum_{(ij)}x_{ij}^4}{3V^*\big(\sum_{(ij)}x_{ij}^2\big)^2}-1 .
\end{equation}
The zero-sum relation $\sum_{(ij)}x_{ij}=0$ forces $\sum_{(ij)}x_{ij}^4=\tfrac12\big(\sum_{(ij)}x_{ij}^2\big)^2$ for any three numbers summing to zero, so the middle term is exactly $1/(6V^*)$ and
\begin{equation}
    \frac{2}{\Pi} - 1 \simeq \frac{2}{\Sig} + \left(\frac{1}{6V^*} - 1\right),
    \label{eq:neareq}
\end{equation}
with $V^*$ the single-occupation variance at the reference equilibrium. Since $V^*\leq\tfrac14$, the right-hand side exceeds the expansion $f(\Sig)\simeq2/\Sig-2/3$ of the benchmark, so Eq.~\eqref{eq:work_tur} is the tighter of the two in this limit.

\paragraph{Two-terminal limit.} With $\e_2=\e_3$ and $x_2=x_3$, the pair $(23)$ drops out as above and the equality condition for Eq.~\eqref{eq:cs}, that $A_k/B_k$ be the same for all $k$, holds on the two surviving pairs, so Eq.~\eqref{eq:work_tur} becomes an equality,
\begin{equation}
    \frac{\var{W}}{\braket{W}^2}=\frac{2}{\Pi}-1=\frac{u\coth(u/2)}{\Sig}-1,
    \label{eq:fermi_two_reservoir}
\end{equation}
the two-qubit relation of Ref.~\cite[Eq.~(A7)]{sacchi21}. The same ratio holds for a discrete-time random walk with probabilities $f_2(1-f_1)$ and $f_1(1-f_2)$ for steps $+1$ and $-1$, respectively, and the remaining probability for a zero step~\cite{rignonbret21}. With $h(u)=u\coth(u/2)$, the two-terminal ratios are $h(u)/\Sig+1$ for oscillators and $h(u)/\Sig-1$ for two-level systems. The same two relations hold for the transient energy exchange between two oscillators or two qubits of equal gap~\cite{saryal21a}, and under a perfect swap the qudit engines of Ref.~\cite{sacchi21a} interpolate between them.

\subsection{A single form for the two media}

Let $\gamma$ denote the normalized second factorial moment of a single occupation, $\braket{a_i(a_i-1)}=\gamma\rho_i^2$, which vanishes for a two-level system, since it holds at most one excitation, and equals $2$ for a thermal oscillator. For the two thermal media considered here the bracket of Eq.~\eqref{eq:pairwise_general} takes the single form
\begin{equation}
    \delta_{ij}^2+V_i+V_j=\delta_{ij}\coth\frac{x_{ij}}{2}+\gamma\,\delta_{ij}^2 ,
\end{equation}
so that, by Eq.~\eqref{eq:chiral_slack},
\begin{equation}
    \braket{W^2}=\sum_{(ij)}\frac{g_{ij}}{\braket{\Sigma_{ij}}}\braket{W_{ij}}^2+\gamma\left(1+\mathrm{FBA}\right)\braket{W}^2 ,
\end{equation}
and Eq.~\eqref{eq:cs} gives the two bounds at once,
\begin{equation}
    \frac{\var{W}}{\braket{W}^2}\;\geq\;\frac{2\kappa^2}{\Pi}+\left(\gamma-1\right)+\gamma\,\mathrm{FBA}.
    \label{eq:unified_bound}
\end{equation}
The two media differ only through this coefficient, which fixes the additive constant and the weight of the forward-backward asymmetry and leaves the channel term untouched.

\subsection{The floor at fixed entropy production}

At fixed $\Sig>0$, the function $h(u)$ is even and increases with $\lvert u\rvert$, so the infimum of the two-terminal relative fluctuations is determined by the smallest accessible $\lvert u\rvert$, including limiting values. We take $u>0$ in what follows, since exchanging the two occupation arguments reverses both $u$ and $\delta$ and preserves $\Sig=\delta u$.

For oscillators, at any fixed $u>0$ the occupation difference $\delta=n_2-n_1$ decreases continuously from infinity to zero as $x_2$ increases from zero to infinity. Thus $\delta u=\Sig$ can be realized for arbitrarily small $u$. Since $h(0^+)=2$, two-terminal configurations approach $2/\Sig+1$. Equation~\eqref{eq:work_tur_bose} bounds all three-terminal configurations, so this is the infimum for the full model at fixed $\Sig$.

For two-level systems the occupation difference is capped. With $x_2=x_3$ and $u=x_1-x_2>0$,
\begin{equation}
    \delta=f_2-f_1\;<\;\half\tanh\frac{u}{2},
    \label{eq:delta_cap}
\end{equation}
the supremum being approached as $x_2\to0$: it is the positivity of the gaps that supplies it, since $\delta$ decreases as the pair is pushed to larger $x$ at fixed $u$. Hence $\Sig=\delta u<y\tanh y$ with $y=u/2$, so that $u>2g(\Sig)$, where $g$ is the inverse on the nonnegative branch. Using $\Sig=g(\Sig)\tanh[g(\Sig)]$ gives
\begin{equation}
    \frac{\var{W}}{\braket{W}^2}=\frac{h(u)}{\Sig}-1\;>\;2\coth^2g(\Sig)-1=1+2\,\mathrm{csch}^2g(\Sig),
    \label{eq:frontier_tls}
\end{equation}
whose right-hand side is approached as $x_2\to0$ at fixed $\Sig$. This two-terminal infimum, the dotted curve in Fig.~\ref{fig:landscape}(b), lies above both $f(\Sig)$ and the right-hand side of Eq.~\eqref{eq:work_tur_simplified}.

Whether the two-level infimum can be lowered by adding a third terminal remains open. None of the sampled three-terminal two-level configurations falls below the dotted curve. The smallest sampled ratio of relative fluctuations to the corresponding curve in Fig.~\ref{fig:landscape} rounds to $1.000$ for each medium.

\section{Comparison with the higher-moment bound}
\label{app:t26}

\subsection{Two-level systems}

For two-level systems $\Pi$ is not an independent quantity: it is twice the average that appears in Eq.~\eqref{eq:higher_moment}. With the measured occupations $n_i,m_i\in\{0,1\}$ and $\Sigma_{\mathbf{n}\to\mathbf{m}}=\sum_i x_i(m_i-n_i)$, a stroke of the cycle either leaves the three occupations unchanged, and then $\Sigma=0$, or exchanges the occupations of a single pair, and then $\Sigma=\pm x_{ij}$: the eight initial states split into two fixed points and six single-pair exchanges. For pair $(ij)$, the exchanges $(0,1)\to(1,0)$ and $(1,0)\to(0,1)$ produce entropies $x_{ij}$ and $-x_{ij}$, respectively. Summing over the third occupation gives their mixture probabilities $\Gamma^+_{ij}/2$ and $\Gamma^-_{ij}/2$, with difference
\begin{equation}
    \half\bigl(\Gamma^+_{ij}-\Gamma^-_{ij}\bigr)=\half\delta_{ij}.
\end{equation}
Summing the channel contributions and using the oddness of $\tanh$ gives
\begin{equation}
    \braket{\tanh(\Sigma/2)}=\sum_{(ij)}\half\delta_{ij}\tanh\frac{x_{ij}}{2}=\frac{\Pi}{2}.
    \label{eq:D_tanh}
\end{equation}
Equation~\eqref{eq:higher_moment} therefore reads $\var{W}/\braket{W}^2\geq2/\Pi-1+\mathrm{FBA}$, and the difference between Eqs.~\eqref{eq:kappa_bound} and~\eqref{eq:higher_moment} is $2(\kappa^2-1)/\Pi-\mathrm{FBA}$.

\subsection{Harmonic oscillators}

For oscillators $\Pi$ and $\braket{\tanh(\Sigma/2)}$ are no longer tied by an identity, since a stroke can carry several excitations across the same pair, and for $\Pi>0$ we show that
\begin{equation}
    2+\frac{2}{\Pi}-\frac{1}{\braket{\tanh(\Sigma/2)}}\;>\;0 ,
    \label{eq:m_bound}
\end{equation}
which by Eq.~\eqref{eq:higher_moment} makes Eq.~\eqref{eq:kappa_bound_bose} the tighter bound whenever the relative fluctuations are defined. The strategy is to bound $\braket{\tanh(\Sigma/2)}$ from below by a quantity we control, and the fluctuation theorem supplies the tool.

Let $\phi$ be any quantity that changes sign when a trajectory of the mixture is reversed. Pairing each trajectory with its reverse in the equal mixture and using the path probability ratio~\eqref{eq:fluctuation_theorem} gives $\braket{\phi}=\braket{\phi\tanh(\Sigma/2)}$, and $\phi=\tanh(\Sigma/2)$ gives $\braket{\tanh^2(\Sigma/2)}=\braket{\tanh(\Sigma/2)}$. For $\braket{\phi^2}>0$, Cauchy--Schwarz then bounds the average from below,
\begin{equation}
    \braket{\tanh(\Sigma/2)}\;\geq\;\frac{\braket{\phi}^2}{\braket{\phi^2}},
    \label{eq:cs_arrow}
\end{equation}
with equality only if $\phi$ is proportional to $\tanh(\Sigma/2)$ on the whole support. Every admissible $\phi$ thus yields a bound, and what remains is to choose one that makes it tight.

We take $\phi$ linear in the quanta that the channels exchange. Let $J_{ij}$ be the number of quanta that the stroke transfers from $i$ to $j$, counted positively in the forward direction and negatively in the backward one, and set
\begin{equation}
    \phi=\sum_{(ij)}\left[\tanh\frac{x_{ij}}{2}+\lambda\right]J_{ij},
\end{equation}
with $\lambda$ a free constant. The zero-sum relation $\sum_{(ij)}\delta_{ij}=0$ makes $\braket{\phi}=-\Pi/2$ whatever the value of $\lambda$, so the numerator of Eq.~\eqref{eq:cs_arrow} is fixed once and for all, and $\lambda$ can be spent entirely on making the denominator small.

That optimization is a quadratic problem in a single variable. The occupations are independent, so the $J_{ij}$ have means $-\delta_{ij}/2$ and covariance $\half\operatorname{diag}(V_i+V_j)+\tfrac14 ss^{\sf T}$, with $s_{ij}=n_i+n_j$. Writing $\sigma_{ij}=n_i+n_j+2n_in_j$, the identities $\tanh(x_{ij}/2)=\delta_{ij}/\sigma_{ij}$ and $V_i+V_j=\sigma_{ij}+\delta_{ij}^2$ allow the minimum over $\lambda$ to be taken in closed form. Substituting it into Eq.~\eqref{eq:cs_arrow} bounds the left-hand side of Eq.~\eqref{eq:m_bound} from below by an exact rational function of the three occupations,
\begin{equation}
    2+\frac{2}{\Pi}-\frac{1}{\braket{\tanh(\Sigma/2)}}\;\geq\;
    \frac{4\prod_{(ij)}\delta_{ij}^2\;R}{\Pi^2\prod_{(ij)}\sigma_{ij}^2\;\sum_{(ij)}\left[\half(V_i+V_j)+\tfrac14 s_{ij}\textstyle\sum_{(kl)}s_{kl}\right]},
    \label{eq:certificate}
\end{equation}
whose value we do not need. Every factor other than $R$ is a square or a sum of positive terms, so the claim rests on the sign of $R$ alone, and that sign can be read off, because $R$ is a polynomial with no negative coefficient in the elementary symmetric functions $e_1,e_2,e_3$ of the three occupations,
\begin{multline}
    R=2e_1^2e_2+4e_1^2e_3+6e_1e_2^2+20e_1e_2e_3+e_1e_2\\
    +16e_1e_3^2+2e_1e_3+4e_2^3+16e_2^2e_3+2e_2^2+16e_2e_3^2+8e_2e_3+9e_3^2 .
\end{multline}
The right-hand side of Eq.~\eqref{eq:certificate} is therefore nonnegative. For $\Pi>0$ it vanishes only when two occupations coincide. Even then the optimizing current has nonzero mean $-\Pi/2$, so at least one of its coefficients in the $J_{ij}$ is nonzero. Its support is unbounded, whereas $\tanh(\Sigma/2)$ is bounded, so Eq.~\eqref{eq:cs_arrow} is strict and Eq.~\eqref{eq:m_bound} follows. The identity behind Eq.~\eqref{eq:certificate} is elementary but long, and we have verified it with computer algebra.

\end{document}